\documentclass[11pt]{article}
\usepackage[margin=1.08in]{geometry}
\usepackage{amsmath,amssymb,amsthm}
\usepackage[hidelinks]{hyperref}
\hypersetup{pdftitle={The permanent as a sum of read-once determinants},pdfauthor={Pushkar S. Joglekar}}
\newtheorem{theorem}{Theorem}
\newtheorem{lemma}[theorem]{Lemma}
\newtheorem{corollary}[theorem]{Corollary}
\newcommand{\F}{\mathbb F}
\newcommand{\rank}{\operatorname{rank}}
\newcommand{\diag}{\operatorname{diag}}
\newcommand{\per}{\operatorname{per}}
\newcommand{\rod}{\operatorname{rod}_{\F}}
\title{The permanent as a sum of read-once determinants}
\author{Pushkar S. Joglekar\\[2pt]
  \small Vishwakarma Institute of Technology, Pune, India\\
  \small \href{mailto:joglekar.pushkar@gmail.com}{\texttt{joglekar.pushkar@gmail.com}}}
\date{December 2026}

\begin{document}
\maketitle

\begin{abstract}
Over every field of characteristic different from two, the minimum number
of read-once determinants whose sum is the \(m\times m\) permanent is
\(2^{\Theta(m)}\). Each summand may use a matrix of any order, with each
variable in at most one entry and arbitrary field elements elsewhere.

To prove the lower bound, we construct an explicit multilinear polynomial
\(F_{b,r}\) as a product of \(r\) blocks on disjoint variables. In each
block, every multilinear monomial in \(b\) data variables has its own
selector variable as its coefficient. For every sufficiently large fixed
\(b\), this product has a linear-size arithmetic formula and requires
\(2^{\Omega(N)}\) read-once determinants in a sum over every field,
where \(N=(b+2^b)r\) is the number of variables. The coefficient columns
indexed by one selector per block form an identity matrix of order
\(2^{br}\). For a single read-once determinant, the same columns have
rank at most \((eb)^{2r}\). For these fixed block widths, approximating
\(F_{b,r}\) over \(\mathbb R\) or \(\mathbb C\) still requires
\(2^{\Omega(N)}\) summands at any fixed relative error below one in
the Euclidean norm of the coefficients.

Outside characteristic two, we use a projection theorem from earlier
joint work to express one block as the permanent of a matrix whose order
depends only on \(b\) and in which each variable occurs once. Placing \(r\)
copies with disjoint variables on the diagonal gives \(F_{b,r}\) as a
restriction of a permanent of order \(O(r)\). Under this restriction
each summand stays read-once, so the lower bound transfers to the permanent.
Ryser's formula gives the upper bound.
\end{abstract}

\section{Introduction}

How many determinants does it take to express the permanent if each
variable may occur only once in each determinant? Ryser's
inclusion--exclusion formula gives at most \(2^m\) summands for the
permanent of order \(m\). We show that exponentially many are necessary
even when each summand can choose its own matrix size, positions for the
variables, and scalar entries.

Fix a field \(\F\). A \emph{read-once determinant} is the determinant of
a square matrix whose entries are variables or field elements, with
each variable in at most one entry. Write \(\rod(f)\) for the least
number of read-once determinants whose sum is \(f\). This allows
arbitrary scalar weights, since adjoining a scalar as a one-by-one
diagonal block multiplies a determinant by that scalar.
Write \(\per_m\) for the permanent of an \(m\times m\) matrix of
distinct variables.

\begin{theorem}[Permanent]\label{thm:permanent}
If \(\operatorname{char}\F\ne 2\), then
\(\rod(\per_m)=2^{\Theta(m)}\). In characteristic two,
\(\rod(\per_m)=1\).
\end{theorem}

The dense permanent has \(m^2\) variables. Our second result gives an
exponent linear in the total number of variables, even for a polynomial
with a linear-size arithmetic formula. We prove this bound first. To
deduce Theorem~\ref{thm:permanent}, we use the projection theorem
from earlier joint work~\cite[Theorem~3]{HJ} to realize one fixed block as a
read-once projection of a permanent, then place copies on the diagonal.
The restriction preserves the read-once property in
each summand.

\subsection*{The explicit polynomial}

Fix positive integers \(b\) and \(r\), and write \([b]=\{1,\ldots,b\}\).
Block \(h\) has \(b\) data variables \(x_{h,1},\ldots,x_{h,b}\)
and a distinct selector variable \(y_{h,S}\) for each subset
\(S\subseteq[b]\). Use disjoint variables in different blocks and set
\begin{equation}\label{eq:witness}
 g_h=\sum_{S\subseteq[b]}y_{h,S}\prod_{i\in S}x_{h,i},
 \qquad F_{b,r}=\prod_{h=1}^r g_h .
\end{equation}
The empty product is \(1\), so \(y_{h,\varnothing}\) is itself a term.
For \(b\ge2\), choosing \(y_{h,\{1,2\}}\) contributes exactly
\(y_{h,\{1,2\}}x_{h,1}x_{h,2}\). To specify a monomial of \(F_{b,r}\),
choose one subset \(S_h\) per block and multiply the corresponding
terms. Each of the \(2^{br}\) choices has coefficient one, because the
selectors recover all the choices. Every other monomial has coefficient zero.

\begin{theorem}[Block products]\label{thm:main}
For all \(b,r\ge1\), the polynomial \(F_{b,r}\) in~\eqref{eq:witness}
has \(N=(b+2^b)r\) variables and an arithmetic formula of size \(O(N)\).
Over every field,
\[
 \rod(F_{b,r})\ \ge\
 \frac{2^{br}}{\displaystyle\sum_{j=0}^r\binom{br}{j}^{\!2}}
 \ \ge\ \left(\frac{2^b}{(eb)^2}\right)^r .
\]
\end{theorem}

To obtain a polynomial in every number \(N\ge1\) of variables, fix the
block width \(b\). Each block uses \(b+2^b\) variables, so write
\(N=(b+2^b)r+t\) with \(0\le t<b+2^b\). Use \(r\) complete blocks
and \(t\) further variables \(z_1,\ldots,z_t\). For this fixed \(b\), set
\begin{equation}\label{eq:allN}
 f_N =
 \prod_{h=1}^r\left(\sum_{S\subseteq[b]} y_{h,S}
                       \prod_{i\in S}x_{h,i}\right)
 \prod_{j=1}^t(1+z_j).
\end{equation}
Each monomial of the block product can be multiplied by any subset of
the \(z_j\). Setting all \(z_j=0\) recovers \(F_{b,r}\) and preserves
the read-once property of every summand. Write \(\gamma_b=2^b/(eb)^2\).
For \(r\ge1\), Theorem~\ref{thm:main} gives
\[
 \rod(f_N)\ge\rod(F_{b,r})\ge\gamma_b^{\lfloor N/(b+2^b)\rfloor}.
\]
When \(r=0\), only the factors \(1+z_j\) remain, and the lower bound is
one since their product is nonzero. For each fixed \(b\) with
\(\gamma_b>1\), the bound grows as \(2^{\Omega(N)}\). Every sufficiently
large \(b\) meets this condition since \(2^b/b^2\) tends to infinity.
We give concrete choices in Section~\ref{sec:block-size}.

\subsection*{Why keep only some coefficients?}

Split the variables into data variables \(x\) and selector variables \(y\).
Put the coefficient of \(x^I y^J\) in row \(I\), column \(J\) of a
matrix. A difficulty with using its rank is already visible in
\(\prod_{i=1}^s(1+x_i y_i)\). Its coefficient matrix is the identity
of order \(2^s\), yet the polynomial is the determinant of a block
diagonal matrix with blocks
\(\left(\begin{smallmatrix}x_i&1\\-1&y_i\end{smallmatrix}\right)\).
Here different columns name different \(x\)-monomials, but naming a
monomial of degree \(j\) uses \(j\) selectors.

Our polynomial lets a single selector name any monomial in a group of
\(b\) data variables. With \(r\) groups, columns of selector degree
\(r\) already give an identity matrix of order \(2^{br}\). We show
that a read-once determinant on \(s\) data variables has rank at most
\(\sum_{j=0}^d\binom{s}{j}^2\) on all columns of selector degree at most
\(d\), however many selectors it uses. At \(s=br\) and \(d=r\), this
upper bound is at most \((eb)^{2r}\). Thus we can choose \(b\) by comparing
the \(2^b\) choices of a data monomial in one block with the factor
\((eb)^2\) in the rank bound. Matrix rank is subadditive, so the
comparison survives arbitrary cancellations.

\subsection*{Relation to earlier work}

Earlier joint work~\cite{AJ} introduced \emph{read-\(k\) determinants},
in which each variable occurs in at most \(k\) entries of a single matrix.
Over the reals, that paper ruled out a single read-once determinant for
the permanent of order at least six by reducing the question to an
elementary symmetric polynomial in four variables.
Over the complex numbers, Ikenmeyer and Landsberg ruled out a single
read-once determinant already for the order-three permanent~\cite{IL}.
Subsequent joint work showed that a read-\(k\) determinant for the
order-\(m\) permanent requires \(k=\Omega(\sqrt m/\log m)\) over every
field of characteristic different from two~\cite[Corollary~8]{HJ}.

Consider the explicit polynomial \(U_n\) from~\cite[Section~5]{HJ}.
For \(n\ge4\), let \(a=\lfloor\log_2 n\rfloor-1\) and
\(\ell=\lfloor n/(2a)\rfloor\). The same selectors \(u_S\) occur across
all \(\ell\) groups of data variables. Grouping the terms by selector gives
\[
 U_n=u_{\varnothing}+
 \sum_{\varnothing\ne S\subseteq[a]}u_S
 \left(\sum_{h=1}^{\ell}\prod_{i\in S}w_{h,i}\right).
\]
Setting all but one data group to zero leaves exactly the selector
polynomial used in one of our blocks. The \(u_S\) can then be set to
the coefficients of any multilinear polynomial on that group.
By counting the occurrences required in each group, the cited paper shows
that over every field a single determinant for \(U_n\) must use some
variable \(\Omega(\sqrt n/\log n)\) times.

The displayed formula also shows that \(U_n\) is a sum of at most
\(2^a\le n/2\) read-once determinants. For each fixed nonempty \(S\),
the products indexed by \(h\) use disjoint variables, and \(u_S\)
appears just once, outside their sum. That summand is therefore a
read-once formula and hence a read-once determinant~\cite[Lemma~6]{AJ}.
The remaining term \(u_{\varnothing}\) is itself a one-entry determinant.

Our \(F_{b,r}\) has a different property. We give the blocks distinct
selectors and multiply them. In the product formula~\eqref{eq:witness},
each \(x_{h,i}\) appears in exactly \(2^{b-1}\) terms of its own block,
one for each subset containing \(i\), and each selector appears once.
Thus \(F_{b,r}\) has a single read-\(2^{b-1}\) determinant.
To see this, give each variable occurrence in
the formula a fresh name. The resulting read-once formula has a
read-once determinant~\cite{AJ}. Restoring the original names in that
matrix uses each variable at most as often as it appeared in the
formula.
Each padding variable \(z_j\) appears just once, so \(f_N\)
in~\eqref{eq:allN} also has a single read-\(2^{b-1}\) determinant.
For fixed \(b\) with \(\gamma_b>1\), this read bound is constant,
and every sum of read-once determinants for \(f_N\) needs
\(2^{\Omega(N)}\) summands, even when a summand uses variables from
every block.

Read-once determinants also have a description in terms of matrix rank.
Consider \(\det(A_0+\sum_i x_i A_i)\), where each variable matrix
\(A_i\) has rank at most one. These polynomials are exactly the read-once
determinants~\cite[Lemma~3.1]{ACGGRS}. Aravind, Chatterjee, Ghosh,
Gurjar, Raj, and Saha study how to reconstruct one such determinant from
its values. They relate reconstruction to the problem of finding a
matrix with specified principal minors~\cite{ACGGRS}. Our proof also
uses determinants of submatrices to describe coefficients. What we
need for a sum is a bound that applies with the \emph{same} choice of
coefficients in every summand, even though the matrices are different.

Chatterjee, Ghosh, Gurjar, and Raj prove that over \(\mathbb R\) and
\(\mathbb C\) the rank-one determinant model is closed under
approximation~\cite[Theorem~1]{CGGR}. This answers the question for
one determinant. For a sum, individual summands may have coefficients
that grow without bound and cancel in the limit. Our rank inequality
applies to the sum itself. It yields polynomial equations in its
coefficients and a quantitative bound on how closely a short sum can
approximate our block product (Section~\ref{sec:approx}).

Pant and Singh studied real linear combinations of determinants obtained
by changing signs of entries in the matrix defining the permanent.
They proved that at least \((8/3)^{\lfloor m/3\rfloor}\) such determinants
are needed. On a block diagonal of three-by-three matrices, every
signing still factors across blocks. This lets them count the sign
assignments on which a summand is nonzero~\cite{PS}. In our model a summand may
move every variable and add scalar entries joining different blocks.
The rank bound allows all these choices.

Coefficient matrices have also been used for multilinear formulas.
Raz studied their rank under partitions of the variables~\cite{RazML}.
Ramya and Rao gave an explicit polynomial in \(O(n)\) variables that
requires \(\exp(\Omega(n/\log n))\) read-once formulas in a sum~\cite{RR}.
Ghosal and Rao exhibited a polynomial with a constant-read formula that
requires \(2^{\Omega(n)}\) read-once formulas in a sum~\cite{GR}.
Read-once formulas form a subclass of read-once determinants~\cite{AJ}.
Our block product gives the same exponential separation when the
summands may range over this larger class. The earlier formula proofs
use random partitions. We use one fixed partition and retain only
columns of low selector degree.

Two recent circuit lower bounds illuminate the role of the read-once
hypothesis. The explicit noncommutative polynomial in equation~(7)
of Raz~\cite{RazNC} becomes, when the variables commute, a product of
binomials \(ac+bd\) on disjoint variables. Each binomial is the
determinant of the matrix with rows \((a,b,0),(0,c,d),(1,0,1)\), so
the whole product is one read-once determinant. For the commutative
permanent, OpenAI's circuit lower bound is
\(\exp(\Omega((\log m/\log\log m)^2))\) outside characteristic
two~\cite{OpenAI}. Each read-once summand on \(m^2\) variables can be
compressed to order at most \(2m^2\) and evaluated with \(m^{O(1)}\)
arithmetic operations~\cite{HJ,Berkowitz}. This gives a lower bound of
the same superpolynomial order on the number of summands.
The exponential bound in Theorem~\ref{thm:permanent} uses the rank
restriction on each determinant.

\section{The polynomial and its coefficient matrix}\label{sec:construction}

Recall the polynomial \(f_N\) from~\eqref{eq:allN}. With block width
\(b\) fixed, write \(N=(b+2^b)r+t\), where \(0\le t<b+2^b\). Then
\[
 f_N=\prod_{h=1}^r
       \left(\sum_{S\subseteq[b]}y_{h,S}\prod_{i\in S}x_{h,i}\right)
       \prod_{j=1}^t(1+z_j).
\]
The factor in parentheses is the block \(g_h\). Setting the extra
variables to zero leaves \(F_{b,r}=\prod_{h=1}^r g_h\) and preserves
each read-once summand. It therefore suffices to prove the lower bound
for \(r\ge1\) complete blocks.

This product has a formula of size \(O((b+2^b)r)\) even if \(b\) varies. To see this, split
the sum defining \(g_h\) according to whether \(S\) contains \(b\).
The first part, for \(b\notin S\), is a block on \(b-1\) data variables.
In the second part, factor out \(x_{h,b}\). What remains is another
block on \(b-1\) data variables, with its own selector labels.
Joining the two smaller formulas uses one multiplication and one
addition. Starting with a single selector for \(b=0\), the resulting
formula for \(g_h\) uses \(2(2^b-1)\) arithmetic operations.
Multiplying the \(r\) block formulas gives the claimed size.

In \(F_{b,r}\), choosing one selector in each block specifies the
entire data monomial. To express this correspondence in a matrix, write
\(x^I=\prod_{i\in I}x_i\) for \(I\subseteq[s]\), with empty product
\(1\), and use the same convention for \(y^J\). For a multilinear
polynomial \(f(x_1,\ldots,x_s,y_1,\ldots,y_m)\) with \(s,m\ge1\), define
\[
 M_d(f)_{I,J}=[x^I y^J]\,f,
 \qquad I\subseteq[s],\quad J\subseteq[m],\quad |J|\le d.
\]
The brackets denote the coefficient of the indicated monomial. For a
fixed split of the variables and a fixed \(d\), \(M_d\) is a linear map.
We will use the following lemma, proved in Section~\ref{sec:lemma}.

\begin{lemma}\label{lem:rank}
If \(D\) is a read-once determinant over \(\F\), then for
\(0\le d\le\min(s,m)\),
\[
           \rank M_d(D)\ \le\ B(s,d),
           \qquad B(s,d):=\sum_{j=0}^d\binom{s}{j}^{\!2}.
\]
\end{lemma}

For one block, the degree-one selector columns give \(2^b\) different
coordinate vectors. A single determinant has rank at most
\(B(b,1)=1+b^2\) on those columns. To handle a product of \(r\) blocks
we apply the lemma anew with all \(br\) data variables. This allows
one summand to use variables from different blocks in the same rows
and columns.

\begin{proof}[Proof of Theorem~\ref{thm:main}]
There are \(s=br\) data variables. In \(M_r(F_{b,r})\), keep just
the columns
\[
                  y_{1,S_1}\cdots y_{r,S_r},
                  \qquad S_1,\ldots,S_r\subseteq[b].
\]
The column indexed by \((S_1,\ldots,S_r)\) has a single one, in
the row indexed by \(\prod_{h=1}^r\prod_{i\in S_h}x_{h,i}\).
Each row occurs this way exactly once. After ordering the columns
accordingly, the selected submatrix is the identity of order \(2^{br}\).
It uses all the rows of \(M_r(F_{b,r})\), so this matrix has full row rank.

Suppose \(F_{b,r}=\sum_{\ell=1}^k D_\ell\). Since \(M_r\) uses the same
rows and columns for every summand, coefficients add entry by entry and
\(M_r(F_{b,r})=\sum_{\ell=1}^k M_r(D_\ell)\). The column space of this
sum lies in the sum of the individual column spaces, so
\begin{equation}\label{eq:count}
             2^{br}\ =\ \rank M_r(F_{b,r})
                 \ \le\ \sum_{\ell=1}^k \rank M_r(D_\ell)
                 \ \le\ k B(br,r),
\end{equation}
where the last inequality follows from Lemma~\ref{lem:rank}.
To estimate \(B(br,r)\), observe that \(b^{-j}\ge b^{-r}\) for
\(0\le j\le r\). The binomial theorem gives
\[
 \sum_{j=0}^r\binom{br}{j}
 \le b^r\sum_{j=0}^{br}\binom{br}{j} b^{-j}
 = b^r(1+1/b)^{br}\le (eb)^r .
\]
The square of the sum bounds the sum of the squares. Substituting in
\eqref{eq:count} proves both inequalities in the theorem.
\end{proof}

\section{The rank bound for one determinant}\label{sec:lemma}

We first write the determinant so that each variable has its own column.
To read off a monomial coefficient we will choose one of two vectors in
each column, according to whether the variable occurs in the monomial.

\begin{lemma}\label{lem:columns}
Let \(D\ne 0\) be a read-once determinant in \(n\ge 1\) variables
\(z_1,\ldots,z_n\). There are \(a_i,b_i\in\F^n\) and
\(\lambda\in\F\setminus\{0\}\) such that
\begin{equation}\label{eq:columns}
 D(z)=\lambda\det(a_1+z_1b_1,\ldots,a_n+z_nb_n).
\end{equation}
\end{lemma}

\begin{proof}
The original determinant is multilinear. A multilinear polynomial is
determined by its values on \(\{0,1\}^n\) over every field. In one
variable \(p(z)=(1-z)p(0)+zp(1)\), and one can apply this identity to
each variable in turn. Choose \(t\in\{0,1\}^n\) with \(D(t)\ne0\).
The original matrix evaluated at \(t\) is an invertible matrix \(A\),
say of order \(q\).

Changing \(z_i\) changes at most one entry. Its coefficient matrix is
therefore \(u_iv_i^{\mathsf T}\), with \(u_i,v_i\) coordinate vectors
in \(\F^q\), or the zero matrix when the variable is absent. Collect
these vectors in the columns of \(U,V\), taking \(u_i=0\) for an absent
variable. The original matrix equals
\(A+U\diag(z-t)V^{\mathsf T}\).
Factor out \(A\) and use
\(\det(I+PQ)=\det(I+QP)\) for rectangular matrices of compatible
sizes. With \(C=V^{\mathsf T}A^{-1}U\) we obtain
\[
       D(z)=\det(A)\det\bigl(I_n+C\diag(z-t)\bigr).
\]
If \(c_i\) is column \(i\) of \(C\), the last determinant has column
\(e_i-t_ic_i+z_i c_i\). This gives~\eqref{eq:columns} with
\(\lambda=\det(A)\).
\end{proof}

The same calculation works if the coefficient matrix of each \(z_i\)
has rank at most one. In that case choose any factorization
\(u_i v_i^{\mathsf T}\) for that matrix. In particular, the proof below
also covers matrices with signed variable entries.

\begin{proof}[Proof of Lemma~\ref{lem:rank}]
The zero determinant has rank zero. Otherwise use~\eqref{eq:columns}
with \(n=s+m\), listing the data variables first. We can drop the
nonzero scalar \(\lambda\) since it does not affect rank.
For a selector set \(J\) with \(|J|\le d\), choose \(b_{s+h}\) in selector column \(h\)
if \(h\in J\), and \(a_{s+h}\) otherwise. Denote the resulting columns
by \(v_1(J),\ldots,v_m(J)\). At least \(m-d\) of them come from the
fixed list of constant selector columns \(a_{s+1},\ldots,a_{s+m}\).

\smallskip\noindent
\emph{Find a common subspace.}
Choose an \(m\)-dimensional subspace \(W\subseteq\F^{s+m}\) containing
all the constant selector columns. Their span can always be extended to
this dimension, even when they are dependent. List the \(2s\) data
choices \(a_1,b_1,\ldots,a_s,b_s\) as the columns of a linear map
\(L:\F^{2s}\to\F^{s+m}\). In the quotient by \(W\) its image has
dimension at most \(s\). By rank-nullity, there is an \(s\)-dimensional
subspace \(K\subseteq\F^{2s}\) such that \(L(K)\subseteq W\).
Both \(W\) and \(K\) are fixed for this determinant, for all choices of
\(J\).

\smallskip\noindent
\emph{Count the data choices that can contribute.}
For each retained column \(J\), consider the function
\[
   T_J(u_1,\ldots,u_s)
   =\det\bigl(Lu_1,\ldots,Lu_s,v_1(J),\ldots,v_m(J)\bigr).
\]
It is multilinear and alternating in its \(s\) arguments. If at least
\(d+1\) arguments lie in \(K\), then at least \(d+1\) data columns and
at least \(m-d\) selector columns all lie in \(W\). This gives at least
\(m+1\) columns in a space of dimension \(m\). They are dependent,
so \(T_J(u_1,\ldots,u_s)=0\).

Take a basis of \(\F^{2s}\) consisting of a basis of \(K\) followed by
a basis of a complement. An alternating multilinear function is
determined by its values on increasing \(s\)-tuples from this basis.
Indeed, expand each argument in the basis. A repeated vector gives
zero, and reordering distinct vectors changes only the sign.
A tuple that uses \(j\) basis vectors from \(K\) uses \(s-j\) from the
complement. All values with \(j>d\) vanish. Hence each \(T_J\) lies
in the same space of functions of dimension at most
\[
           \sum_{j=0}^d \binom{s}{j}\binom{s}{s-j}=B(s,d).
\]

To recover the original matrix column \(J\), evaluate \(T_J\) on one
tuple for each row \(I\). In argument \(i\), use the original coordinate
vector mapped by \(L\) to \(b_i\) if \(i\in I\), and the one mapped
to \(a_i\) otherwise. Multilinearity in the columns of~\eqref{eq:columns}
shows that these values are precisely the entries of column \(J\), up
to the common scalar \(\lambda\). This evaluation is a fixed linear map
on the space of functions for all \(J\), so the resulting columns span
a space of dimension at most \(B(s,d)\).
\end{proof}

Over \(\mathbb C\), the count \(B(s,d)\) also gives the dimension of
the vector space underlying the \(d\)-th osculating space of the
Grassmannian of \(s\)-planes in \(\mathbb C^{2s}\) in its Pl\"ucker
embedding~\cite[Corollary~2.4]{MR}. In the proof above, the essential
point is that one choice of \(K\) works for all the retained
coefficient columns of a given determinant, over every field.

\section{The permanent}\label{sec:perm}

\begin{proof}[Proof of Theorem~\ref{thm:permanent}]
Suppose \(\operatorname{char}\F\ne2\). By the projection
theorem~\cite[Theorem~3]{HJ}, every multilinear polynomial over \(\F\)
is the permanent of a matrix in
which each variable occurs exactly once and all other entries are
scalars. Fix any \(b\) with \(\gamma_b>1\) and
apply the theorem to a \emph{single} block \(g_h\) in~\eqref{eq:witness}.
It has \(b+2^b\) variables, so the resulting matrix has some order
\(C_b\) independent of \(r\).

Put \(r\) copies of this matrix on the diagonal, with fresh variables in
each copy and zeros off the diagonal. A permutation contributing to its
permanent must preserve every block. The permanent is therefore the
product of the \(r\) block permanents, namely \(F_{b,r}\). Moreover each
variable of \(F_{b,r}\) occupies just one entry of the whole matrix.

For \(m\ge C_b\), take \(r=\lfloor m/C_b\rfloor\) and add a scalar identity
block to reach order \(m\) if needed. This describes a substitution in
the generic permanent \(\per_m\). Under the same substitution, each
read-once determinant in an expression for \(\per_m\) remains read-once.
Indeed, each surviving variable replaces just one of the \(m^2\) original
variables, and that original variable occurs at most once in each summand.
Thus \(\rod(\per_m)\ge\rod(F_{b,r})\ge
\gamma_b^{\lfloor m/C_b\rfloor}=2^{\Omega(m)}\), since \(b\) is fixed
and \(\gamma_b>1\).

For the upper bound, Ryser's inclusion--exclusion formula is
\begin{equation}\label{eq:ryser}
 \per_m(Z)=\sum_{T\subseteq[m]}(-1)^{m-|T|}
                   \prod_{i=1}^m\left(\sum_{j\in T}z_{ij}\right).
\end{equation}
Indeed, a term in the expanded product chooses one column for each row.
On summing over \(T\), its total weight is zero unless it chooses every
column. In that case its choices form a permutation and its weight is
one~\cite{Ryser}. A sum of variables \(z_1+\cdots+z_t\) for \(t\ge1\)
is the read-once determinant
\[
                \det\begin{pmatrix}
                    0 & (z_1,\ldots,z_t)\\
                    -\mathbf{1} & I_t
                \end{pmatrix},
\]
where \(\mathbf{1}\) is a column of \(t\) ones. For a fixed \(T\), the
row sums in~\eqref{eq:ryser} use disjoint variables, so their product
is one block diagonal read-once determinant. The empty-set term is
zero. This gives \(\rod(\per_m)\le 2^m\).
In characteristic two all permutation signs equal one, so the generic
determinant itself computes \(\per_m\).
\end{proof}

\section{Approximation}\label{sec:approx}

The matrix argument also gives a quantitative lower bound when the
coefficients are allowed to change. Over \(\mathbb R\) or \(\mathbb C\)
write \(\|f\|_2^2\) for the sum of the squared absolute values of the
monomial coefficients of \(f\).

\begin{corollary}\label{cor:approx}
Let \(b,r\ge1\). Suppose \(P\) is a sum of \(k\) read-once determinants and
\(\|P-F_{b,r}\|_2\le\varepsilon\|F_{b,r}\|_2\) for \(0\le\varepsilon<1\).
Then
\[
              k\ \ge\ (1-\varepsilon^2)
                        \frac{2^{br}}{B(br,r)} .
\]
\end{corollary}

\begin{proof}
Put \(R=2^{br}\). The target has exactly \(R\) nonzero coefficients,
all one, so \(\|F_{b,r}\|_2^2=R\). In \(M_r(P)\) take the \(R\times R\)
submatrix \(A\) on the columns used in the proof of
Theorem~\ref{thm:main}, in the order giving the identity for \(F_{b,r}\).
As in~\eqref{eq:count}, summing the rank bounds from
Lemma~\ref{lem:rank} gives \(\rank M_r(P)\le k B(br,r)\).
Thus the submatrix \(A\) has rank \(t\le k B(br,r)\).
Its squared error
\(\|I_R-A\|_{\mathrm F}^2\), the sum of the squared absolute values of
the entries of \(I_R-A\), is at most \(\varepsilon^2R\), since it uses
only coefficients counted in the total error.

On the kernel of \(A\), the map \(I_R-A\) is the identity. Extend an
orthonormal basis of this kernel to one of the whole space. The squared
Frobenius norm is the sum of the squared norms of the images of the
basis vectors, so it is at least \(R-t\). Combining the two bounds
gives \(k B(br,r)\ge t\ge (1-\varepsilon^2)R\).
\end{proof}

There is also an algebraic version of the exact lower bound. Over an
algebraic closure of \(\F\), every sum of \(k\) read-once determinants
satisfies \(\rank M_r\le kB(br,r)\). This condition is given by the
vanishing of matrix minors, each a polynomial in the coefficients.
It therefore holds on the Zariski closure of these sums. Since the
chosen submatrix of \(F_{b,r}\) is the identity, the exact lower bound
also holds for the minimum \(k\) in such a closure.

\section{Choosing the block size}\label{sec:block-size}

Theorem~\ref{thm:main} gives a lower bound of \(\gamma_b^r\), where
\(\gamma_b=2^b/(eb)^2\). For \(r\) complete blocks, the exponent per
variable in base two is \(\log_2(\gamma_b)/(b+2^b)\). Increasing \(b\)
lets one selector name a monomial in more data variables and also
increases the number of selectors each block needs.

With \(b=10\), each block has \(10+2^{10}=1034\) variables and
\(\gamma_{10}=1024/(100e^2)\approx1.386\). This already gives an
exponential lower bound. In fact every fixed \(b\ge10\) works, since
\(\gamma_{b+1}/\gamma_b=2(b/(b+1))^2>1\) for \(b\ge3\).

The choice \(b=11\) gives a particularly simple bound for \(f_N\).
Each block uses \(11+2^{11}=2059\) variables, and \(11e<32\) gives
\(\gamma_{11}=2048/(121e^2)>2\). For \(N\ge2059\), the polynomial
in~\eqref{eq:allN} has \(r=\lfloor N/2059\rfloor\ge1\) complete blocks.
Hence
\[
 \rod(f_N)\ge\gamma_{11}^{\,r}>2^{\lfloor N/2059\rfloor}.
\]
The same \(f_N\) has a single read-\(1024\) determinant, since
\(2^{b-1}=1024\) at this width. For a single complete block, the first
bound in Theorem~\ref{thm:main} gives at least
\(\lceil 2048/(1+11^2)\rceil=17\) read-once summands.

\section*{Acknowledgment and statement on AI use}

I thank OpenAI's ChatGPT (Astra 6.2) for its help with this work.
I used ChatGPT and Codex to explore candidate constructions, develop
the coefficient-rank argument, and draft and revise the exposition.  Author takes full responsibility for the mathematical claims, proofs, and the final text.

\end{document}